\documentclass[letterpaper, 10 pt, conference]{ieeeconf}  % Comment this line out if you need a4paper

\IEEEoverridecommandlockouts                              % This command is only needed if 
\usepackage{graphicx} % for pdf, bitmapped graphics files
\usepackage{amsmath}
\usepackage{amssymb}  % assumes amsmath package installed
\usepackage{amsthm}
\usepackage{xcolor}
\usepackage{booktabs}
\usepackage{mathtools}

\theoremstyle{definition}
\newtheorem{definition}{Definition}[section]
\newtheorem{remark}{Remark}[section]
\newcommand{\spacedot}{\hspace{-1pt}\cdot\hspace{-2pt}}

\title{\LARGE \bf
Total Least Squares identification of Kernel Dirac structures*
}
\author{G.J.E. van Otterdijk$^{1, 2}$, S. Weiland$^{1}$ and M. Schoukens$^{1}$
\thanks{\hrule \vspace{1mm}*This work is funded by the European Union (Horizon Europe, ERC, COMPLETE, 101075836). Views and opinions expressed are however those of the author(s) only and do not necessarily reflect those of the European Union or the European Research Council Executive Agency. Neither the European Union nor the granting authority can be held responsible for them.} %
\thanks{$^{1}$ Control Systems, dept. of Electrical Engineering, Eindhoven University of Technology, The Netherlands.}%
\thanks{$^{2}$ Corresponding author:{\tt\small g.j.e.v.otterdijk@tue.nl}}%
}

\begin{document}

\maketitle
\thispagestyle{empty}
\pagestyle{empty}

\begin{abstract}
Port-Hamiltonian systems modelling has gained traction in recent years due to its cross-domain modelling, excellent interconnectivity and guaranteed dissipativity. However, existing identification methods for these types of systems focus exclusively on obtaining input-state-output representations of the system, which are restricted to modelling the behaviour of a specific input-output mapping. In this work, an alternative parametrization of port-Hamiltonian systems is considered, focusing on the identification of the systems' Dirac structure instead. By shifting to the Dirac structure, signals are treated equally without having to make an a priori distinction between inputs and outputs. Both an ordinary least squares and total least squares approach are considered to estimate the model parameters, of which a comparison is provided for a simulated example, taking into account varying noise levels.
\end{abstract}

\section{INTRODUCTION}
% Models are important and are used for many tasks.
In modern engineering applications, detailed system models are of great importance and are necessary for various tasks; from enabling control methods and performing diagnostics to guiding the design and development of the next generation of systems.
Especially in context of the ever-increasing performance requirements for new systems, a thorough understanding of their dynamics is essential.

% Usually, models are identified for a specific task. We want general models instead.
Within the system-theoretic world, focus has often been on the development of models for a specific task. While such a modelling approach might work perfectly fine to solve the problem at hand, the resulting models lack the capability to describe the general dynamics of the system.
As such, complex systems might require multiple models of the same underlying dynamics each separately handling scenarios such as control, diagnostics or design.
It seems therefore attractive to instead identify a core model of the underlying physical system, from which the necessary representation can be derived depending on the task.

% Behavioral systems theory exists.
The concept of general purpose models is not new. The behavioral approach to system theory, introduced by J.C. Willems \cite{polderman1998introduction}, aims to describe systems through their underlying physical laws instead of a specific set of equations. In this way, the behavioral approach focuses on a set of trajectories from which multiple different input-output relations can later be derived whenever necessary.

% Can be extended to the port-Hamiltonian framework.
An extension to this behavioral way of thinking can be found in the \emph{port-Hamiltonian systems} (PHS) theory \cite{schaft2014porthamiltonian}, in which the focus shifts to energy-based modelling through the system's Hamiltonian function. This is then combined with a port-based perspective on the exchange of energy between internal subsystems as well as with the environment.
As such it allows for the seamless modelling of multi-domain physical systems, guarantees that models are dissipative and remains within the behavioral way of thinking, where no upfront definitions of input and output signals are necessary.

% A lot of work on the theoretical side of PHS, but limited in identification options.
With these powerful properties, it is no surprise that much work has been done to expand it's theoretical foundation. Consider for example the extension to the distributed parameter setting \cite{rashad2020twenty}, or the work on irreversible port-Hamiltonian systems \cite{ramirez2022overview}. Significant efforts have also been made to develop control frameworks for PHS, ranging from model-based methods such as passivity based control \cite{ortega2008control} to the increasingly model-free methods found in adaptive or learning control \cite{nageshrao2015port}. However, while some control-oriented work takes the identification of the underlying model into account \cite{beckers2023data}, many others simply assume the availability of an accurate system model, even though obtaining accurate model parametrizations remains a challenging issue. Since first-principles approaches are time-consuming and can be prone to structural modelling errors, data-driven identification methods are often required, especially for larger systems.

% Modern identification methods out there:
Recently, several methods have been proposed to identify models of port-Hamiltonian systems. Building on the Hamiltonian neural networks introduced in \cite{greydanus2019hamiltonian}, a proposal for a pHNN is made in \cite{desai2021port}, but which imposes a very specific resistive structure. Stable PHNNs are introduced in \cite{roth2025stable}, which are able to obtain stable models of PHS but are only capable of modelling systems with a single equilibrium. Alternative methods are formulated in \cite{cherifi2025nonlinear} and \cite{neary2023compositional}, which achieve good results, but require the availability of state measurements for the identification process. This issue is avoided in the Output-Error port-Hamiltonian neural networks, where only input-output data is required, resulting in stable long term simulations \cite{moradi2026port}.

% All of the existing methods identify input-state-output models
However, an overarching trend between these approaches is the focus on identifying an input-state-output formulation of the underlying port-Hamiltonian system. While this is an adequate formulation to capture a selected input-output behaviour, it represents an inherent a priori partitioning of the data by the user. Additionally, these type of formulations often only consider noise in the target variable, neglecting potential noise in the other signals. As a result, when the operation of the system changes, or if different goals need to be addressed with the model, the previously chosen input-output partition might be limiting. For example, an input-state-output model of an electrical circuit identified in a voltage driven setting can not describe the dynamics of that same circuit when operating in a hybrid voltage-current driven setting.

% An alternative to the input-state-output formulation
An alternative to these input-state-output formulations is provided by the Dirac structure of a system \cite{courant1990dirac}. Functioning as the key routing specification of a port-Hamiltonian system, it contains the necessary information to derive the relevant input-state-output formulation for whichever input-output behaviour is selected \cite{duindam2009modeling}. Thus, by focusing on the Dirac structure instead of the input-state-output formulation, a model can be obtained that covers the general dynamics regardless of any chosen input-output partition.

% Therefore, this paper will focus on the identification of Dirac structures directly
Therefore, the main contribution of this paper is an identification method for the direct identification of Dirac structures from the measured flow and effort signals. With regard to the rest of this paper, Section \ref{sec:preliminaries} introduces key aspects from port-Hamiltonian systems theory and details the representation to be identified. Afterwards, Section \ref{sec:methods} defines the identification approach and presents two methods to obtain accurate parameter estimates. Finally, Section \ref{sec:results} validates the proposed methods performance on a simulation example, while Section \ref{sec:conclusions} highlights the contributions and reflects on the present limitations.

\section{PORT-HAMILTONIAN SYSTEMS}
\label{sec:preliminaries}
Port-Hamiltonian systems theory combines port-based and energy-based modelling. Whereas the classical Hamiltonian approach only focuses on the conservation of energy through a Hamiltonian function, the port-Hamiltonian framework adds the concepts of energy dissipation and interaction with the environment. A detailed overview is provided in \cite{schaft2014porthamiltonian}, of which several key aspects are reiterated here.

\begin{figure}
    \centering
    \includegraphics[width=\linewidth]{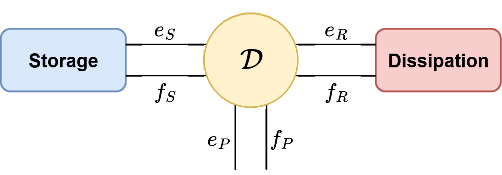}
    \caption{Structure of a port-Hamiltonian system.}
    \label{fig:PHS_diagram}
    \vspace{-5mm}
\end{figure}

Systems are represented as the interconnection of ideal components, which are categorized as being either \emph{energy-storing} or \emph{energy-dissipating}. Connections between these elements as well as \emph{external connections} are made through ports, which themselves are power preserving and consist of a conjugate pair of \emph{flow} and \emph{effort} variables. The overall connection structure is detailed by a so-called \emph{Dirac structure}, which is energy conserving, while the internal energy dissipation is described by a \emph{resistive structure}. A port-Hamiltonian system can thus be defined by the composition of a Dirac structure and a resistive structure according to Figure \ref{fig:PHS_diagram}.

\subsection{Dirac structures}
At the core of PHS theory is the Dirac structure, $\mathcal{D}$, which acts as a routing specification or interconnection structure between the various elements in the system. As mentioned before, these connections are made through ports consisting of a flow and effort variable $(f, e) \in \mathcal{F} \times \mathcal{E}$, where $\mathcal{F}$ is the space of flows and $\mathcal{E} \coloneqq \mathcal{F}^{*}$ is the dual space of efforts.
In the usual case where these spaces are finite-dimensional linear spaces, the power through a given port is defined as $\left< e \mid f \right> = e^{\top}f$. The Dirac structure links the relevant port (flow and effort) variables together in such a way that the total power over all ports is equal to zero, thus describing a power-preserving interconnection by definition. More formally,
\begin{definition}
    A subspace $\mathcal{D} \subset \mathcal{F} \times \mathcal{E}$ is a Dirac structure if \\
    \begin{enumerate}
        \item $\left< e \mid f \right> = 0$ for all $(f, e) \in \mathcal{D}$,
        \item dim($\mathcal{D}$) = dim($\mathcal{F}$).
    \end{enumerate}
\end{definition}
in which the first property corresponds to power-conservation, while the second indicates that the Dirac structure must have maximal dimension. \\

Dirac structures can be formulated in several different representations. Since the main interest of this work lies in the identification of finite-dimensional systems, the focus will be on the matrix kernel representation here.

Every finite dimensional Dirac structure can be represented in the matrix kernel form
\begin{equation}
\label{eq:dirac_kernel}
    \mathcal{D} = \left\{ (f, e) \in \mathcal{F} \times \mathcal{E} \mid Ff + Ee = 0\right\},
\end{equation}
for the $n \times n$ matrices $F$ and $E$ satisfying the power preserving condition $EF^{\top} + FE^{\top} = 0$, and the dimensionality condition, rank$\left[F \; E \right] = \text{dim}(\mathcal{F})$.

In case there are no algebraic equations in the system, the matrices $F$ and $E$ are non-singular \cite{schaft2014porthamiltonian}, and all of the dynamics can be shifted to one side. For instance, a mapping from the efforts to the flows will be given as 
\begin{equation}
\label{eq:Etilde}
    f = F^{-1}Ee = \Tilde{E}e,
\end{equation}
while the mapping from the flows to the efforts is given by
\begin{equation}
\label{eq:Ftilde}
    e = E^{-1}Ff = \Tilde{F}f.
\end{equation}

\subsection{Energy-storing elements}
Consider for example springs storing potential mechanical energy, masses storing kinetic mechanical energy or capacitors storing electrical energy. All of these and more are included in the category of energy-storing elements in the port-Hamiltonian framework.
The port variables associated to these elements are denoted with $(f_{S}, e_{S})$, where as a notational convention the total power $e_{S}^{\top}f_{S}$ indicates the power flowing into the Dirac structure from the storage components.
A systems total energy storage is defined by the combination of a state space $\mathcal{X}$ and a Hamiltonian function $H: \mathcal{X} \rightarrow \mathbb{R}$. From this viewpoint, the vector of storage flows is given by the state derivative, which lies in the tangent space of $\mathcal{X}$ at $x$, i.e. $-\dot{x} = f_{S} \in \mathcal{F}_{S} = T_{x}\mathcal{X}$. Furthermore, the vector of storage efforts is given by the gradient of the Hamiltonian with respect to the states and lies in the cotangent space of $\mathcal{X}$ at $x$, i.e. $\frac{\partial H}{\partial x}(x) = e_{S} \in \mathcal{E}_{S} = T_{x}^{*}\mathcal{X}$.

\subsection{Energy-dissipating elements}
\label{sec:energy-dissipating elements}
Internal energy dissipation in the system is modelled by energy-dissipating or resistive elements and can be caused by components such as dampers, resistors or even friction effects. The accompanying port variables are denoted as $(f_{R}, e_{R})$ and have the property due to their dissipative nature that the total power flowing into the Dirac structure is negative, i.e. $e^{\top}_{R}f_{R}\leq 0$. The termination of these ports can be described by a resistive structure $\mathcal{R} \in \mathcal{F}_{R} \times \mathcal{E}_{R}$ which lies in the space of resistive flows $\mathcal{F}_{R}$ and the dual space of resistive efforts $\mathcal{E}_{R} \coloneqq \mathcal{F}_{R}^{*}$.
Matching the geometric interpretation of Dirac structures, linear resistive structures can be modelled as subspaces in the matrix kernel form,
\begin{equation}
    \mathcal{R} = \left\{(f_{R}, e_{R}) \in \mathcal{F}_{R} \times \mathcal{E}_{R} \mid F_{R}f_{R} + E_{R}e_{R} = 0 \right\},
\end{equation}
with the energy dissipation property $F_{R}E^{T}_{R} = E_{R}F^{T}_{R} \geq 0$ and the dimensionality condition $\text{rank}\left[F_{R} \; E_{R}\right] = \text{dim}(f_{R})$, where $F_{R}$ and $E_{R}$ are appropriately dimensioned matrices.

\subsection{External connections}
The connection of the considered system with its environment is modelled through the external port variables $(f_{P}, e_{P}) \in \mathcal{F}_{P} \times \mathcal{E}_{P}$, with $\mathcal{F}_{P}$ the space of external flows and $\mathcal{E}_{P} \coloneqq \mathcal{F}_{P}^{*}$ the dual space of external efforts.
An example of such a port in the electrical setting can be an externally provided current as the flow and the induced voltage as the effort, or the opposite externally provided voltage as the flow and the resulting current as the effort.

Combining these external ports with the energy-storing and dissipating elements and maintaining the power preserving nature of the Dirac structure, i.e. $e_{S}^{\top}f_{S} + e_{R}^{\top}f_{R} + e_{P}^{\top}f_{P} = 0$, the power balance of the system becomes
\begin{equation}
\begin{aligned}
    \frac{dH}{dt} &= -e_{S}^{\top}f_{S}, \\
    &= e_{R}^{\top}f_{R} + e_{P}^{\top}f_{P}, \\
    &\leq e_{P}^{\top}f_{P},
\end{aligned}
\end{equation}
indicating that the change in internal energy can never exceed the externally supplied power. By selecting $e_{P} = y$ and $f_{P} = u$ it can be seen that this is equivalent to the well-known dissipativity inequality $\frac{dH}{dt} \leq y^{\top}u$.

\subsection{Port-Hamiltonian dynamics}
Consider a state space $\mathcal{X}$ and a Hamiltonian $H: \mathcal{X} \rightarrow \mathbb{R}$ defining the energy-storage. A port-Hamiltonian system on $\mathcal{X}$ can then be defined by a Dirac structure,
\begin{equation}
    \mathcal{D} \subset T_{x}\mathcal{X} \times T_{x}^{*}\mathcal{X} \times \mathcal{F}_{R} \times \mathcal{E}_{R} \times \mathcal{F}_{P} \times \mathcal{E}_{P},
    \nonumber
\end{equation}
and a resistive structure
\begin{equation}
    \mathcal{R} \subset  \mathcal{F}_{R} \times \mathcal{E}_{R}.
    \nonumber
\end{equation}
Let the composition $\mathcal{D} \circ \mathcal{R}$ then be written as the graph of a linear mapping from $\mathcal{E}_{s} \times \mathcal{E}_{p}$ to $\mathcal{F}_{s} \times \mathcal{F}_{p}$,
\begin{equation}
\label{eq:dirac_resistive_composition}
\begin{aligned}
    \mathcal{D} \circ \mathcal{R} = \biggl\{&(f_{S}, e_{S}, f_{P}, e_{P}) \in T_{x}\mathcal{X} \times T_{x}^{*}\mathcal{X} \times \\
    &\mathcal{F}_{P} \times \mathcal{E}_{P} \; \bigg|
    \begin{bmatrix}
        f_{S} \\
        f_{P} \\
    \end{bmatrix} = K
    \begin{bmatrix}
        e_{S} \\
        e_{P} \\
    \end{bmatrix}
    \biggr\},
\end{aligned}
\end{equation}
where $K$ contains both a skew-symmetric and a symmetric positive semi-definite component.

\section{METHODS}
\label{sec:methods}
In order to obtain a model that covers the underlying dynamics of the system and is independent of a selected input-output behaviour, this section will focus on the identification of a Dirac structure in the matrix kernel form \eqref{eq:dirac_kernel}. Obtaining such a model allows for the prediction of the external flows from the external efforts as in \eqref{eq:Etilde}, while the dependence of the external efforts on the external flows can be modelled by considering \eqref{eq:Ftilde}.

\subsection{Dataset}
As a first step, consider the available measurements. In an ideal case, measurements are available for all port variables, leading to a dataset containing $N$ samples, i.e. 
\begin{equation}
\label{eq:dataset_ideal}    
D_{N, ideal} = \left\{(\bar{f}^{k}_{S}, \bar{f}^{k}_{P}, \bar{f}^{k}_{R}, \bar{e}^{k}_{S}, \bar{e}^{k}_{P}, \bar{e}^{k}_{R})\right\}_{k=1}^{N},
\end{equation}
where the superscript $(\cdot)^{k}$ for $k=1, ..., N$ indicates the sample number.
However, assuming full measurement of the resistive port variables in this manner is rather optimistic, as these flows and efforts are quite difficult to measure in practice. Therefore a reduced measurement case is considered instead, where only access to storage and external port variable measurements is assumed, i.e. 
\begin{equation}
\label{eq:dataset_reduced}
    D_{N, reduced} = \left\{(\bar{f}^{k}_{S}, \bar{f}^{k}_{P}, \bar{e}^{k}_{S}, \bar{e}^{k}_{P})\right\}_{k=1}^{N}.
\end{equation}
Across all measurements, it is assumed that the sampled flows and efforts are affected by independent, zero-mean finite-variance white measurement noise $w^{k}_{f}$ and $w^{k}_{e}$, i.e. $\bar{f}^{k} = f^{k} + w^{k}_{f}$ and $\bar{e}^{k} = e^{k} + w^{k}_{e}$. As such, while the noiseless true quantities obey the port-Hamiltonian dynamics, the noisy sampled quantities may not.

\subsection{Model structure}
Consider a PHS as described by the composition of a Dirac structure and a resistive structure in \eqref{eq:dirac_resistive_composition}, with the storage and external port variables $f = \left[f_{S} \; f_{P} \right]^{\top}$ and $e = \left[e_{S} \; e_{P} \right]^{\top}$. Let $n_{S}$ and $n_{P}$ respectively indicate the number of storage and external ports, leading to the total number of ports in the system $n_{T} = n_{S} + n_{P}$.
In the most general form, this leads to the model parametrization:
\begin{equation}
    \begin{bmatrix}
        f_{S} \\
        f_{P} \\
    \end{bmatrix} =
    \begin{bmatrix}
        \hat{K}_{SS} & \hat{K}_{SP} \\
        \hat{K}_{PS} & \hat{K}_{PP} \\
    \end{bmatrix}
    \begin{bmatrix}
        e_{S} \\
        e_{P} \\
    \end{bmatrix},
\end{equation}
where $\hat{K}_{ij}$ are parametrized matrices of the appropriate dimensions. In total, this model consists of $n_{T}^{2}$ model parameters. However, through the presence of structural properties, the number of model parameters can significantly be reduced.

First of all, under the common assumption that there is no feedthrough in the external port \cite{moradi2026port}, $\hat{K}_{PP} = 0$. Secondly, without feedthrough the external matrices are known to be eachother's transpose in the port-Hamiltonian setting, i.e. $\hat{K}_{PS} = \hat{K}_{SP}^{\top}$.
Following notational conventions from literature \cite{schaft2014porthamiltonian}, $\hat{K}_{SP}$ will be denoted as the external matrix $\hat{G}$.
Finally, to add interpretability to the obtained parametrization, the storage matrix $\hat{K}_{SS}$ can be used to derive the energy conserving structure matrix $\hat{J}$ and the dissipation matrix $\hat{R}$ by decomposing it into skew-symmetric and symmetric parts according to
\begin{equation}
\label{eq:JRdecomposition}
    \begin{aligned}
        \hat{J} &= \frac{1}{2}(\hat{K}_{SS}-\hat{K}_{SS}^{\top}), \\
        \hat{R} &= \frac{1}{2}(\hat{K}_{SS}+\hat{K}_{SS}^{\top}). \\
    \end{aligned}
\end{equation}
To satisfy the underlying dissipation property, as detailed in \ref{sec:energy-dissipating elements}, the matrix $\hat{R}$ should be positive semi-definite. Because the decomposition in \eqref{eq:JRdecomposition} does not guarantee this, a projection of $\hat{R}$ to the nearest symmetric positive semi-definite matrix must be made. This is done through the eigenvalue decomposition $\hat{R} = QDQ^{\top}$, with $D$ a diagonal matrix containing the eigenvalues. By replacing all negative eigenvalues with zeros, i.e. $D_{+} = \text{max}(D, 0)$, the projected matrix $\hat{R}_{+} = QD_{+}Q^{\top}$ is guaranteed to be symmetric positive semi-definite.

\begin{remark}
Note that the decomposition \eqref{eq:JRdecomposition} always results in a positive semi-definite matrix $R$ for a PH system. However, due to the noise in the samples, the estimated $\hat{R}$ may deviate from this. Nevertheless, with a consistent estimator and the number of samples going to infinity, $N \rightarrow \infty$, the noisy estimate $\hat{R}$ will also converge to a positive semi-definite matrix, reducing the projection distance to 0.
\end{remark}

\noindent
Combining these structural properties leads to the model parametrization:
\begin{equation}
\label{eq:model_reduced}
    \begin{bmatrix}
        f_{S} \\
        f_{P} \\
    \end{bmatrix} =
    \begin{bmatrix}
        \hat{J}-\hat{R}_{+} & \hat{G} \\
        \hat{G}^{\top} & 0 \\
    \end{bmatrix}
    \begin{bmatrix}
        e_{S} \\
        e_{P} \\
    \end{bmatrix},
\end{equation}
where the matrix $\hat{J} = -\hat{J}^{\top}$ is the skew-symmetric structure matrix, $\hat{R}_{+} = \hat{R}_{+}^{\top} \geq 0$ is the positive semi-definite dissipation matrix and $\hat{G}$ is the external matrix. The underlying model parameters for $\hat{K}_{SS}$ and $\hat{K}_{SP}$ are contained in the parameter vector $\theta = \left[\theta_{SS} \; \; \theta_{SP} \right]^{\top} \in \mathbb{R}^{n_\theta}$, with $n_{\theta} = n_{S}^{2} + n_{S}n_{R}$ being the total number of unique parameters in this reduced model.

\subsection{Linear-in-the-parameters formulation}
In order to obtain estimates for the parameter vector $\theta$, \eqref{eq:model_reduced} is reformulated as a linear-in-the-parameters problem $A\theta \approx B$. It is trivial to derive a binary transformation matrix $T \in \mathbb{R}^{n_{T}^{2} \times n_{\theta}}$ such that for each set of sampled flows and efforts $(f_{k}, e_{k}) \in D_{N}$, \eqref{eq:model_reduced} can be written as
\begin{equation}
    \underbrace{
    \begin{bmatrix}
        e_{k}^{\top} & & \\
        & \ddots & \\
        & & e_{k}^{\top} \\
    \end{bmatrix}}_{A_{k}}
    T \theta =
    \underbrace{
    \begin{bmatrix}
        | \\
        f_{k} \\
        | \\
    \end{bmatrix}}_{B_{k}},
\end{equation}
where $A_{k}$ is a $n_{T} \times n_{T}^{2}$ block diagonal matrix, with $n_{T}$ blocks of $e_{k}^{\top}$ on the diagonal while $B_{k}$ is simply the column vector containing the flows. Collecting all of the measurements into the tall matrices $A$ and $B$ yields:
\begin{equation}
    \underbrace{
    \begin{bmatrix}
        A_{1} \\
        \vdots \\
        A_{N}
    \end{bmatrix}
    T}_{A} \theta =
    \underbrace{
    \begin{bmatrix}
        B_{1} \\
        \vdots \\
        B_{N} \\
    \end{bmatrix}}_{B}
\end{equation}

\subsection{Ordinary least squares (OLS)}
To obtain estimates for the parameters $\hat{\theta}$, the ordinary least squares algorithm can be applied,
\begin{equation}
\begin{aligned}
    \hat{\theta}_{OLS} \coloneqq \arg \min_{\theta} ||\Delta B||_{F} \\
    \text{subject to }A\theta = B + \Delta B,
\end{aligned}
\label{eq:OLS}
\end{equation}
where the error on the output is minimized according to the Frobenius norm $||\cdot||_{F}$. Under the condition that $A$ is of full column rank, the unique solution to \eqref{eq:OLS} is given by:
\begin{equation}
    \hat{\theta}_{OLS} = (A^{\top}A)^{-1}A^{\top}B.
\end{equation}
However, in case of noise on both the flows and efforts, and thus also in $A$ and $B$, the OLS solution will be biased. 

\subsection{Total least squares (TLS)}
In contrast to the OLS approach, the total least squares algorithm assumes noise on all of the data, thus avoiding the bias. It can be applied to find estimates for the model parameters,
\begin{equation}
\begin{aligned}
    \hat{\theta}_{TLS} \coloneqq \arg \min_{\theta} ||\left[\Delta A \; \Delta B\right]||_{F} \\
    \text{subject to } (A+\Delta A)\theta = B + \Delta B,
\end{aligned}
\end{equation}
where the errors on both the $A$ and $B$ matrices are minimized according to the Frobenius norm. Similar to the ordinary least-squares approach, the total least squares solution is unique, as long as all the singular values of the data matrix, $\left[A \; B\right]$, are unique \cite{markovsky2007overview}. As a result, it can be determined through the singular value composition of the data,
\begin{equation}
    \left[A \; B\right] = U \Sigma V^{\top}
\end{equation}
with $U$ a $m n_{T} \times m n_{T}$ matrix, $\Sigma$ the $m n_{T} \times n_{\theta}$ singular value matrix and $V$ a $n_{T} \times n_{T}$ matrix. Then, the total least squares estimate is given by
\begin{equation}
    \hat{\theta}_{TLS} = -V_{12}V_{22}^{-1},
\end{equation}
where V is partitioned across the last column and last row such that $V_{12} \in \mathbb{R}^{n_{\theta} \times 1}$ and $V_{22} \in \mathbb{R}^{1 \times 1}$ according to
\begin{equation}
    V \coloneqq 
    \begin{bmatrix}
        V_{11} & V_{12} \\
        V_{21} & V_{22} \\
    \end{bmatrix}.
\end{equation}
\begin{remark}
Note that the TLS estimate exists only if $V_{22}$ is non-singular, which is the case for the majority of practical problems \cite{markovsky2007overview}. For the problem setting considered in this paper, with independent, white, finite-variance additive noise on the flows and efforts, the TLS algorithm is also a weakly consistent estimator of the true parameter values \cite{markovsky2007overview}.
\end{remark}

\section{SIMULATION STUDY}
\label{sec:results}
In order to validate the functioning of the proposed identification scheme, this section studies a simulated example. Data is gathered for a chained mass-spring-damper system, which is then used to estimate suitable model parameters. Afterwards, a comparison is made between the TLS and OLS methods, with regard to parameter accuracy and simulation fit under various noise levels.

\subsection{Data generating system}
\begin{figure}
    \centering
    \includegraphics[width=\linewidth]{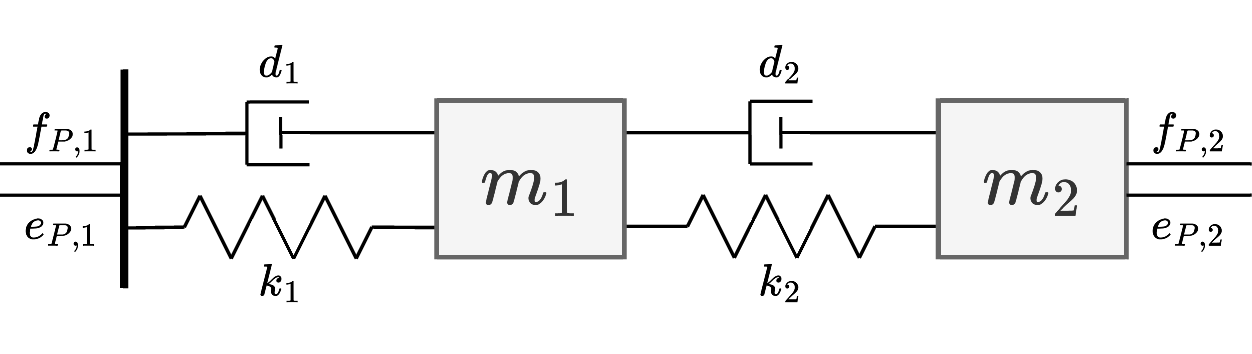}
    \caption{Mass-spring-damper system connected to a movable wall, with external ports at either end.
    \vspace{-5mm}}
    \label{fig:MSD_setup}
\end{figure}

Consider a mass-spring-damper system connected to a movable wall as shown in Figure \ref{fig:MSD_setup}, with the spring displacements $q$ and momenta of the masses $p$ as the internal states, the Hamiltonian $H(x) = \frac{1}{2}q^{\top}Kq + \frac{1}{2}p^{\top}M^{-1}p$ and dimensions $n_{S}=4$, $n_{P}=2$ and $n_{T}=6$.
Because there are resistive elements in this system in the form of dampers, the aim is to identify the port-Hamiltonian system as the composition of a Dirac structure with a resistive structure as in \eqref{eq:dirac_resistive_composition}. Furthermore, external ports are present at either end of the system, exciting it with either a force or an imposed velocity, yielding the following representation:
\begin{equation}
    \begin{bmatrix}
        f_{S, 1} \\ 
        f_{S, 2} \\ 
        f_{S, 3} \\ 
        f_{S, 4} \\ 
        f_{P, 1} \\ 
        f_{P, 2} \\ 
    \end{bmatrix} = 
    \begin{bmatrix}
        0 & 0 & \text{-}1 & 0 & \text{-}1 & 0 \\
        0 & 0 & 1 & \text{-}1 & 0 & 0 \\
        1 & \text{-}1 & d_{1}\text{+}d_{2} & \text{-}d_{2} & 0 & 0 \\
        0 & 1 & \text{-}d_{2} & d_{2} & 0 & \text{-}1 \\
        1 & 0 & 0 & 0 & 0 & 0 \\
        0 & 0 & 0 & 1 & 0 & 0 \\
    \end{bmatrix}
    \begin{bmatrix}
        e_{S, 1} \\ 
        e_{S, 2} \\ 
        e_{S, 3} \\ 
        e_{S, 4} \\ 
        e_{P, 1} \\ 
        e_{P, 2} \\ 
    \end{bmatrix}
\end{equation}
where $d_{1}=1$ and $d_{2}=0.5$ are the damping coefficients.

Data is gathered for this system by exciting either the flow or effort variable for each external port in the system. For the example shown here, the external efforts are excited, although any selection could be considered. The excitation signals are independent of each other and are sampled from the following multisine:
\begin{equation}
    e^{k}_{P, z} = \sum_{j=1}^{100} \sin(2 j \pi f_{0} k T_{s} + \phi_{j,z}),
\end{equation}
with the ground frequency $f_{0} = 0.1$ and random phases $\phi_{j, z}$ uniformly sampled from $[0, 2\pi)$. Additionally, $T_{s}= \frac{1}{f_{s}}$ represents the sampling time, leading to the sampled effort variable at external port $z$, $e^{k}_{P, z}$ with $z=1, ..., n_{P}$, at time $t=kT_{s}$. Given the system matrix $K$, the resulting flows can then be determined for each sample. For the datasets considered in this section, the system is simulated for 25 seconds, at a sampling rate of $f_{s}=40$Hz, yielding $N=1000$ samples per dataset. An independent realization of white Gaussian noise is added to each of the sampled signals to simulate measurement noise. The \emph{signal-to-noise ratio}, defined as the ratio between the power of the signal and the power of measurement noise, SNR$=\frac{P_{signal}}{P_{noise}}$, is set to 10dB if not mentioned otherwise.

\subsection{Results}
Given the set of $N$ flow and effort samples $D_{N, reduced}$ as in \eqref{eq:dataset_reduced}, the parameters of the model as in \eqref{eq:model_reduced} are estimated through both the OLS and the TLS methods as described in Section \ref{sec:methods}. The estimation process is repeated for 100 Monte Carlo realizations each on a uniquely generated dataset, i.e. different initial states and excitation signals.

\begin{figure}
    \centering
    \includegraphics[width=\linewidth]{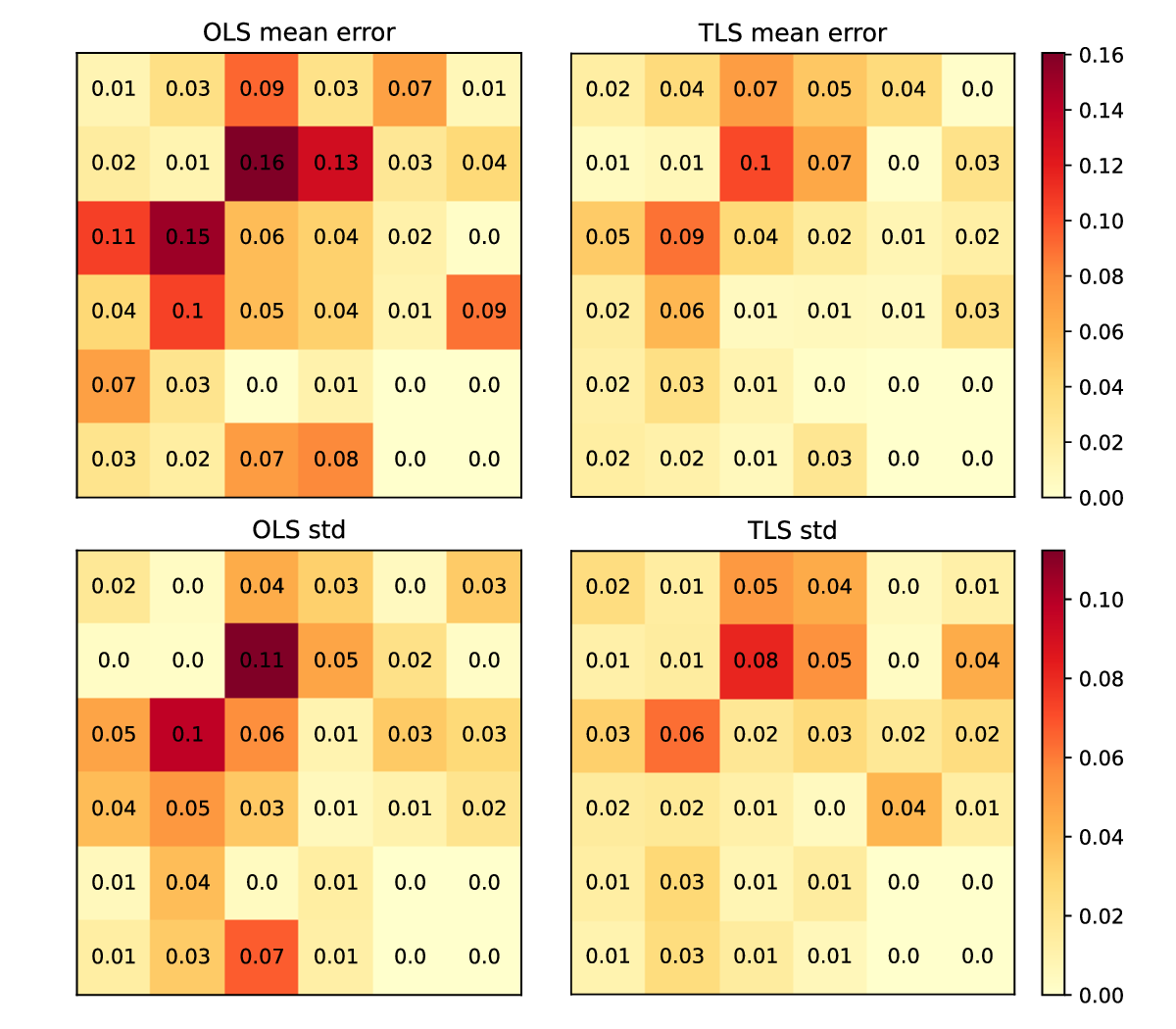}
    \caption{Overview of the parameter estimation accuracy resulting from the Monte Carlo simulation. The top subplots indicate the mean parameter error obtained by TLS and OLS respectively, while the bottom subplots indicate their standard deviation.
    \vspace{-5mm}}
    \label{fig:parameter_estimates}
\end{figure}

The results of this estimation process are provided in Figure \ref{fig:parameter_estimates}, where the mean and standard deviation of the individual model parameters are given for both the OLS and TLS approaches. As expected, it immediately becomes clear that the TLS estimate beats the OLS estimate in both the average error as well as the variance.
This is in line with the expectations since the TLS approach is specifically designed to handle noise on all measured quantities as is the case here.

To gain a more qualitative view on the obtained parameters, the simulation accuracy  of the model is validated on an unseen noiseless test set in two distinct scenarios. In the first, the efforts are provided and the flows need to be predicted, while in the second the flows are provided and the efforts need to be predicted. Intuitively, both of these scenarios correspond to a different selection of input-output behaviours. Therefore, if the model is able to capture both cases even though it only has data from one setting, it shows that, indeed, the underlying dynamics are captured instead of a specific input-output mapping.

\begin{figure}
    \centering
    \includegraphics[width=\linewidth]{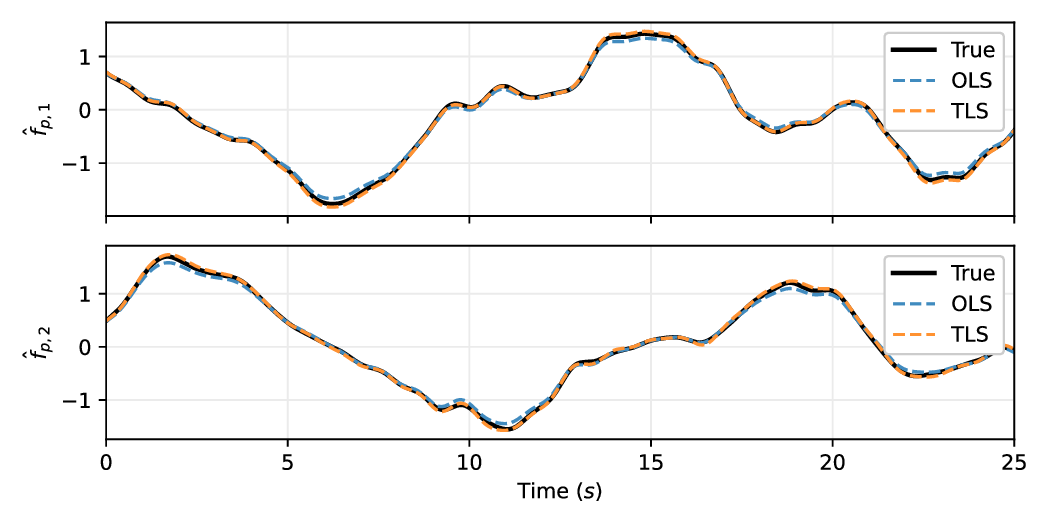}
    \caption{Simulation comparison between OLS and TLS models when predicting the external flows based on the external efforts.
    \vspace{-3mm}}
    \label{fig:simulation_flow}
\end{figure}

Starting with the prediction of flows for a given set of efforts, Figure \ref{fig:simulation_flow} shows the model performance for the first scenario. Each of the subplots shows one of the external flow signals and both the TLS and OLS predictions for that signal. It can be seen that both the TLS and OLS approaches approximate the true data quite well, although there is a slight mismatch in the OLS estimate, showcasing a small bias. 

\begin{figure}
    \centering
    \includegraphics[width=\linewidth]{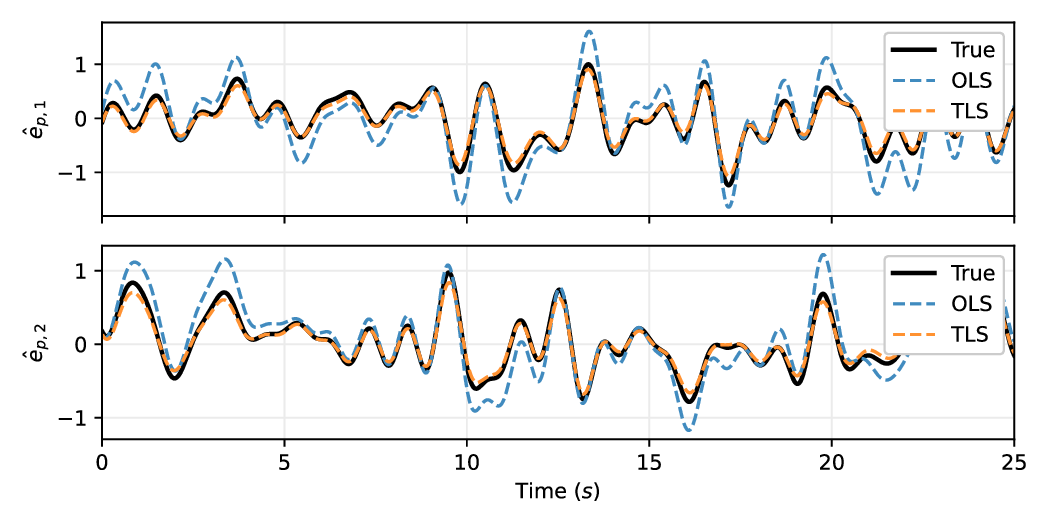}
    \caption{Simulation comparison between OLS and TLS models when predicting the external efforts based on the external flows.
    \vspace{-5mm}
    }
    \label{fig:simulation_effort}
\end{figure}

The story is different when examining the model accuracy on the second task, as shown in Figure \ref{fig:simulation_effort}, where the efforts are predicted based on a given set of flows. In this case, the TLS significantly outperforms the OLS method with regard to the fitting accuracy.
Because the OLS method attempts to explain all of the variance as noise in the selected output signal, it is subsequently unable to handle any noise in the selected input signal. On the other hand, the TLS approach treats all measured signals equally and is sufficiently able to handle the noise in both the external flow and effort signals.
Overall, this prediction task shows that the parametrization of the kernel Dirac structure through TLS is not just applicable for the input-output setting in which it was optimized, but rather is able to generalize the underlying model dynamics.

Finally, the effects of the noise level on the prediction accuracy are considered. Table \ref{tab:SNR-tests} indicates the achieved \emph{Normalized Root Mean Square Error} (NRMSE) on the noiseless test set for both prediction tasks for either model estimated at various noise levels. Across these results, it should be noted that while OLS and TLS perform similarly on the $\hat{f}_{P}$ prediction task, the TLS approach significantly outperforms its counterpart on the $\hat{e}_{P}$ prediction task, showing the better generalizability of the TLS method.
At the same time, it can be observed that the gap between the methods decreases and eventually vanishes at very low noise levels, reflecting that the methods only differ in their handling of noise.

\begin{table}[thpb]
    \centering
    \caption{Overview of OLS and TLS simulation performance.}
    \begin{tabular}{ccccc}
    \toprule
    & \multicolumn{2}{c}{$\hat{f}_{P}$ NRMSE} & \multicolumn{2}{c}{$\hat{e}_{P}$ NRMSE} \\
    \cmidrule(lr){2-3} \cmidrule(lr){4-5}
    SNR (dB) & OLS & TLS & OLS & TLS \\
    \midrule
    10 & $ \mathbf{1.00 \spacedot 10^{\text{-}1}}$ & $ 1.02 \spacedot 10^{\text{-}1}$ & $ 3.02 \spacedot 10^{\text{-}1}$ & $ \mathbf{1.39 \spacedot 10^{\text{-}1}}$ \\
    20 & $ 1.69 \spacedot 10^{\text{-}2}$ & $ \mathbf{1.14 \spacedot 10^{\text{-}2}}$ & $ 4.86 \spacedot 10^{\text{-}1}$ & $ \mathbf{3.46 \spacedot 10^{\text{-}1}}$ \\
    30 & $ 2.57 \spacedot 10^{\text{-}3}$ & $ \mathbf{2.32 \spacedot 10^{\text{-}3}}$ & $ 6.79 \spacedot 10^{\text{-}3}$ & $ \mathbf{6.36 \spacedot 10^{\text{-}3}}$ \\
    40 & $ 7.85 \spacedot 10^{\text{-}4}$ & $ \mathbf{7.69 \spacedot 10^{\text{-}4}}$ & $ 2.57 \spacedot 10^{\text{-}3}$ & $ \mathbf{2.55 \spacedot 10^{\text{-}3}}$ \\
    \bottomrule
    \end{tabular}
    \vspace{-3mm}
    \label{tab:SNR-tests}
\end{table}

\section{CONCLUSIONS AND FUTURE WORK}
\label{sec:conclusions}
This paper offers an alternative model parametrization for port-Hamiltonian systems, avoiding the restrictive input-output thinking present in existing identification algorithms. A total least squares approach shows that noise on all of the measurements can be handled effectively, thus allowing for an equal treatment of the flow and effort variables. The requirement to measure both the external and storage port variables currently limits the practical applicability of the method, as these measurements may be difficult to obtain for real-world systems. Future work will investigate how to identify the port-Hamiltonian dynamics directly from noisy flow and effort measurements of the external ports only.

%%%%%%%%%%%%%%%%%%%%%%%%%%%%%%%%%%%%%%%%%%%%%%%%%%%%%%%%%%%%%%%%%%%%%%%%%%%%%%%%
%\addtolength{\textheight}{-12cm}   % This command serves to balance the column lengths
                                  % on the last page of the document manually. It shortens
                                  % the textheight of the last page by a suitable amount.
                                  % This command does not take effect until the next page
                                  % so it should come on the page before the last. Make
                                  % sure that you do not shorten the textheight too much.

% Setting parskip=0pt for the bibliography removes spacing between references
{\parskip=0pt
\bibliographystyle{ieeetr}
\bibliography{references}
}

\end{document}